# Resolving Grain-Boundary Migration Kinetics in Nanocrystalline Metals through Machine Learning

Yichen Yang [a*], Yazhuo Liu [a], Ting Zhu [a], Olivier Pierron [a], Josh Kacher [b]

[a] Woodruff School of Mechanical Engineering, Georgia Institute of Technology, Atlanta, GA 30332, USA

[b] School of Materials Science and Engineering, Georgia Institute of Technology, Atlanta, GA 30332, USA

* Corresponding author: yyang3025@gatech.edu

## Abstract

Grain-boundary (GB) migration during deformation is typically inferred from changes in average grain size, which obscure the kinetics of individual GBs. Here, we introduce a machine-learning-assisted framework integrating GB segmentation, temporal tracking, and image registration to quantify GB migration directly from in situ transmission electron microscopy (TEM) videos. Analysis of over 5,500 GB tracks in nanocrystalline Ni and Al films reveals that, during loading transients, GB migration velocities in Ni decrease with decreasing strain rate and increase upon reloading, whereas those in Al remain comparatively constant. GBs in the coarser-grained Al film exhibit higher migration velocities, despite the generally expected reduction in GB-mediated plasticity with increasing grain size. Although migration velocity correlates weakly with local GB curvature and segment length within individual specimens, analysis of triple-junction motion suggests that the enhanced migration activity at larger grain sizes could result from reduced geometrical constraints imposed by the surrounding GB network. By extending conventional GB migration analysis from selected boundaries to large populations of individual GBs, the present methodology provides an experimental basis for identifying the factors governing GB migration kinetics and developing physically based models of deformation-induced microstructural evolution.

# 1. Introduction

As the grain size of metals decreases into the nanocrystalline (nc) regime, grain-boundary (GB)-mediated mechanisms play an increasingly important role in accommodating plastic strain [1, 2]. Among these GB mediated mechanisms, GB motion is distinctive in its ability to accommodate plastic strain through shear coupling while simultaneously altering the grain structure [3, 4]. Boundary migration can be driven by shear stresses or by differences in stored energy arising from heterogeneous deformation between neighboring grains, even at temperatures where thermally driven grain growth is negligible [4-6]. The resulting evolution of the GB network can, in turn, influence subsequent plastic deformation, with the extent of grain growth commonly assessed by comparing microstructures before and after deformation [7, 8]. Such measurements reveal the net outcome of GB motion but do not establish when individual boundaries migrate, how rapidly they move, or how much of the GB network is active [9]. Addressing these questions requires time-resolved measurements of GB migration.

In situ transmission electron microscopy (TEM) allows GB migration to be observed directly [10, 11]. However, statistically characterizing the spatial and temporal heterogeneity of GB migration requires consistent tracking of a large population of GBs throughout deformation. An additional challenge arises from the fact that GB migration only describes boundary motion relative to the surrounding lattice rather than relative to a fixed spatial reference frame [12]. Consequently, changes in GB positions during deformation experiments must be distinguished from specimen deformation and rotation [12, 13]. Although machine learning (ML) has recently enabled automated GB identification in bright-field TEM images [14-16], identifying GBs in individual frames does not establish their temporal correspondence or distinguish migration from deformation-induced displacement. Here, we develop an ML-assisted framework that addresses these challenges and enables the extraction of individual GB migration histories across a large population of GBs throughout deformation. This capability extends in situ TEM analysis of GB motion beyond the kinetics of selected boundaries to a quantitative description of the spatial and temporal heterogeneity of GB migration across a polycrystalline microstructure. We apply the framework to nc Ni and Al films to examine the evolution of migration rates under different loading conditions and their correlations with local microstructural features.

## 2. Experimental and analytical methods

### 2.1. Specimen fabrication and in situ experiments

Freestanding nc Ni (100 nm thick) and Al (100 and 200 nm thick, denoted Al-100 and Al-200, respectively) films were fabricated by electron-beam lithographic patterning of Si substrates, electron-beam evaporation of the metals, and lift-off to form dog-bone-shaped tensile specimens, followed by selective etching of the underlying Si to release the freestanding gauge sections (additional fabrication details can be found in Refs. [17-19]). Tensile testing was performed using a custom microelectromechanical-system (MEMS) platform developed in our previous work [20, 21]. Figures 1a–c shows the MEMS tensile testing device, specimen-mounting region, and freestanding gauge section, respectively. Initial microstructures of the Ni and Al-200 films are shown in Figs. 1d and 1e, respectively, both exhibiting weak, nearly random out-of-plane crystallographic textures. Given the similar deposition conditions, Al-100 is expected to exhibit a texture similar to that of Al-200. Manual tracing of bright-field TEM images gives mean grain sizes of $16 \pm 4$ nm for Ni, $55 \pm 14$ nm for Al-100, and $93 \pm 29$ nm for Al-200.

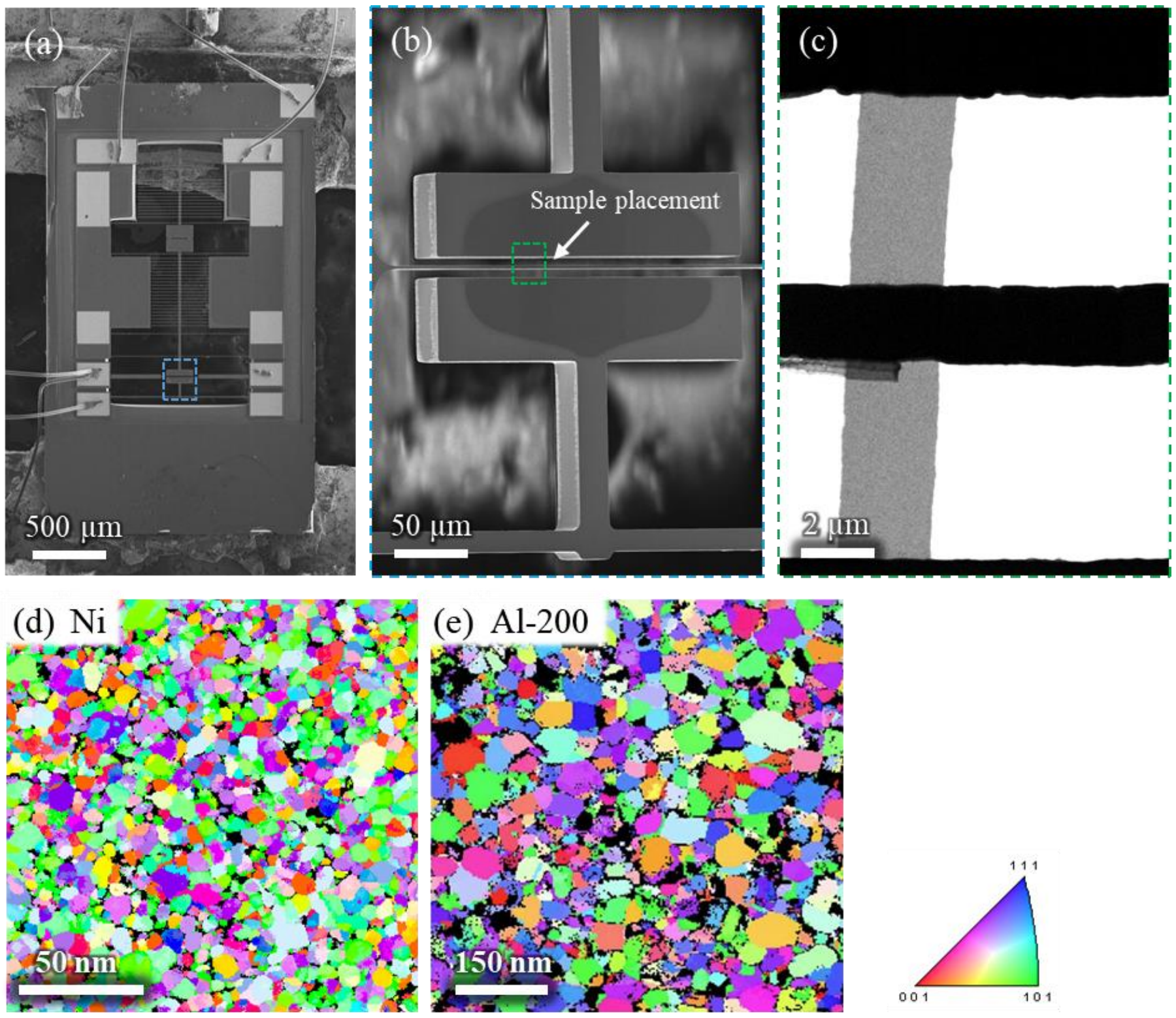

**Fig. 1.** MEMS-based in situ tensile testing platform and initial microstructures of nanocrystalline Ni and Al films. (a) Secondary electron scanning electron microscopy (SEM) image of the MEMS tensile testing device. (b) Enlarged view of the central testing region indicating the specimen placement. (c) Bright-field TEM image of a freestanding tensile gauge section. (d, e) Inverse pole figure (IPF) orientation maps of the undeformed Ni (d) and Al-200 (e) films, colored according to the crystallographic directions parallel to the film normal, adapted from Refs. [17] and [19], respectively.

Experiments were conducted at room temperature in a Thermo Fisher Tecnai F30 TEM operated at 300 kV. Bright-field TEM videos were recorded using a Gatan OneView camera at 3.2 frames $s^{-1}$. GB tracking was performed using approximately every 10th recorded frame, corresponding to a temporal interval of 3.1 s. The spatial calibrations were approximately 0.6 to 0.75 nm $pixel^{-1}$. Two loading protocols were employed to examine GB migration under different deformation conditions. Two in situ TEM sequences (Ni and Al-200) were analyzed during monotonic tensile loading beyond the elastic limit at a nominal strain rate of $10^{-4}$ $s^{-1}$. Four deformation transients were analyzed, including two consecutive transients in the Ni specimen and one each in the Al-100 and Al-200 specimens. For these transients, the specimens were initially loaded to approximately 4% plastic strain, followed by a hold at fixed actuator displacement. During these holds, the specimens continued to deform due to the compliance of the

specimen–MEMS system, resulting in creep-like strain accumulation and gradual stress relaxation, as described in more detail in Ref. [18].

## 2.2. U-Net-based GB identification

Figure 2 summarizes the image analysis workflow. Synthetic training images were generated by combining Voronoi-based polycrystalline microstructures [22] with simulated defect contrast (Fig. 2a). Each image was decomposed into three input channels, the original image, a low-pass-filtered image, and a high-frequency component, to capture GB features at different spatial frequencies. A U-Net [23] with a dilated-convolution bottleneck was used to predict GB probability and affinity maps (Fig. 2b). The network was implemented in PyTorch on a workstation equipped with an Intel Xeon W-2265 processor (12 cores, 3.50 GHz). Of the 1,000 synthetic samples, 850 were used for training and 150 for validation. Training was performed over 80 epochs using $192 \times 192$-pixel image patches, a batch size of 2, and an initial learning rate of $3 \times 10^{-4}$. The training objective combined segmentation and affinity prediction losses with consistency regularization between different contrast realizations of the same grain structure.

The trained network was subsequently applied to individual TEM frames, from which GB centerlines were extracted and associated across successive frames to establish their temporal identities. Affine registration was performed to remove apparent GB displacement arising from global specimen deformation and image drift, allowing migration to be quantified from the residual normal displacements (Fig. 2c). Repeating this procedure throughout the video yields time-resolved migration histories for large populations of GBs, as illustrated for nc Al in Figure 2d.

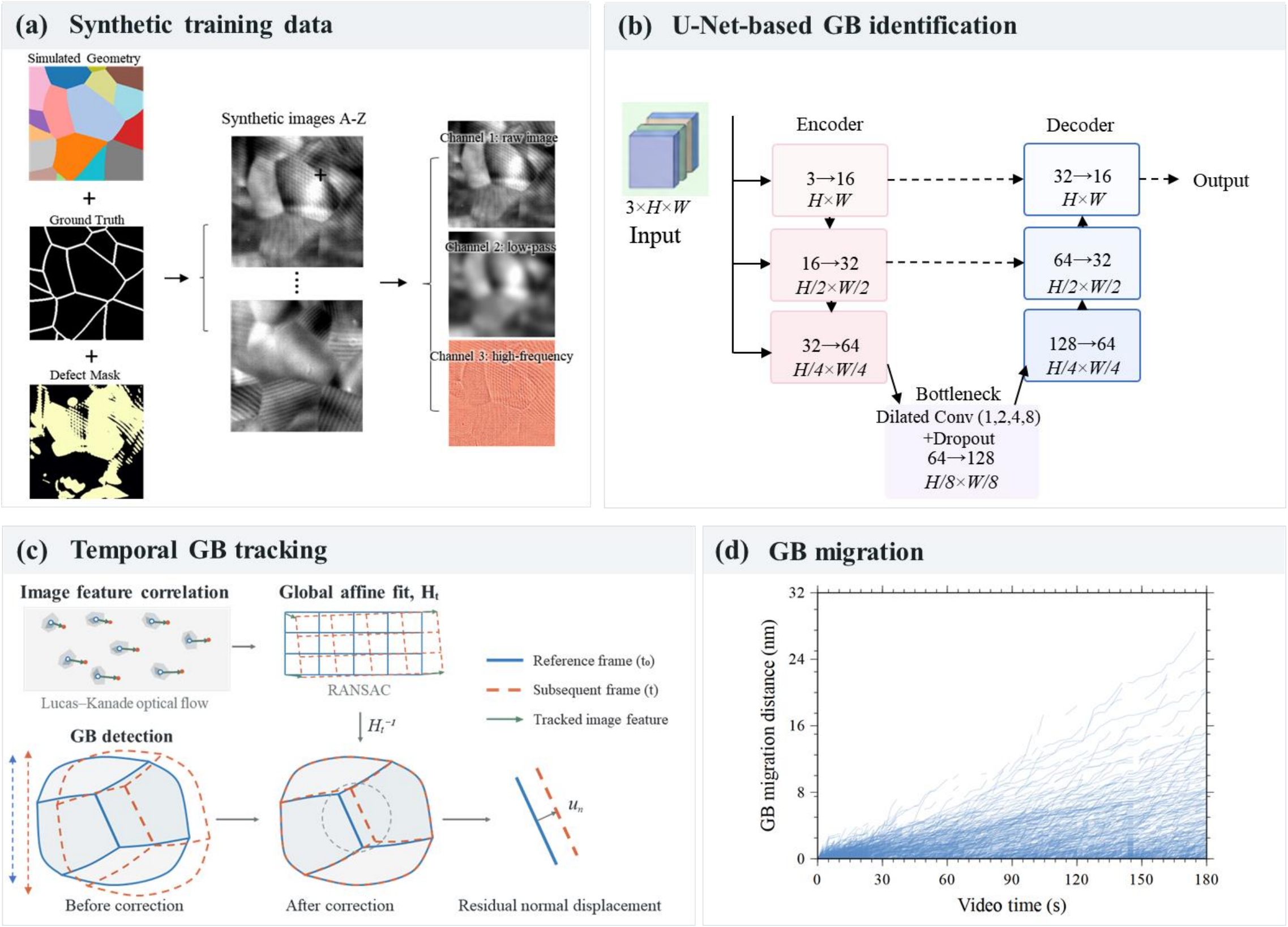

**Fig. 2.** Machine-learning-assisted framework for quantifying GB migration kinetics from in situ TEM videos. (a) Synthetic training-image generation and three-channel input preparation. (b) U-Net architecture used to predict GB probability and affinity maps. (c) Temporal GB tracking, affine registration, and measurement of local normal displacements of a GB. (d) Cumulative migration distances of individual GBs during the nc Al-200 transient, with each curve representing one GB track.

### 2.3. Image-derived strain and strain rate

Grayscale contrast features distributed throughout the TEM images were identified using the Shi–Tomasi feature detector [24] and tracked between successive frames using pyramidal Lucas–Kanade optical flow [25]. This feature-tracking approach has previously been successfully applied to drift correction in TEM images [26]. Similar correlation technique have been employed in TEM-based digital image correlation to measure local deformation [13]. The in-plane deformation within the field of view is assumed to be homogeneous, so that the deformation can be described by a global affine transformation that accounts for translation, rotation, and normal and shear deformation. The transformation was fitted using random sample consensus (RANSAC) [27] to reduce the influence of tracking errors. This image-registration procedure was performed separately from GB tracking. The affine transformation is given by

$$\begin{bmatrix} x_t \\ y_t \\ 1 \end{bmatrix} = \boldsymbol{H}_t \begin{bmatrix} x_0 \\ y_0 \\ 1 \end{bmatrix} \tag{1}$$

where $(x_0, y_0)$ is a coordinate in the reference frame, $(x_t, y_t)$ is the corresponding coordinate in frame $t$; $\boldsymbol{H}_t$ is the $3 \times 3$ homogeneous affine transformation matrix at frame $t$, whose upper-left $2 \times 2$ submatrix defines the in-plane deformation gradient, $\boldsymbol{F}_t$. The apparent Green–Lagrange strain tensor was then calculated as

$$\boldsymbol{E}_t = \frac{1}{2}\left(\boldsymbol{F}_t^{\mathrm{T}} \boldsymbol{F}_t - \boldsymbol{I}\right) \tag{2}$$

where $\boldsymbol{I}$ is the identity tensor and $\boldsymbol{E}_t$ represents the image-derived strain relative to the reference frame. The apparent axial strain was obtained by projecting the strain tensor onto the tensile direction:

$$\varepsilon_t^{\mathrm{app}} = \boldsymbol{a}^{\mathrm{T}} \boldsymbol{E}_t \boldsymbol{a} \tag{3}$$

Here, $\varepsilon_t^{\mathrm{app}}$ is the apparent axial strain at time $t$, and $\boldsymbol{a}$ is the unit vector along the tensile direction. Unlike the specimen-averaged strains obtained from actuator and load-sensor displacements in previous studies [20, 21], the axial strain measured in the present study represents the average deformation within the field of view of the high-magnification TEM images. Although both the measured strain and strain rate are in good agreement with the corresponding specimen-averaged measurements (not shown), we refer to the image-derived strain as the apparent axial strain to distinguish it from the directly measured specimen-averaged strain. To reduce frame-to-frame fluctuations, the apparent strain history was smoothed using an 11-point, third-order Savitzky–Golay filter. The corresponding apparent strain rate was calculated by numerically differentiating the smoothed strain with respect to time, using central finite differences for interior points and one-sided differences at the endpoints. As an example of this approach, Figure S1 shows the apparent axial strain and corresponding apparent strain rate calculated from TEM images during a Ni deformation transient.

## 2.4. GB tracking and migration analysis

GB segments were associated between successive frames using spatial proximity, path overlap, geometric consistency, and junction connectivity. Ambiguous associations were rejected. Before calculating migration, the accepted GB centerlines were mapped back to the reference configuration using the affine transformation:

$$\tilde{\boldsymbol{r}}_i(s,t) = \boldsymbol{H}_t^{-1}\boldsymbol{r}_i(s,t) \tag{4}$$

where $\boldsymbol{r}_i(s,t)$ is the observed position of GB $i$ at position $s$ along the centerline and time $t$, and $\boldsymbol{H}_t$ is the affine transformation defined in Eq. (1). The affine transformation was used to remove global deformation before measuring residual GB displacement. The residual displacements were then projected onto the local normal of the reference boundary:

$$u_{\mathrm{n},i}(s_k,t) = [\tilde{\boldsymbol{r}}_i(s_k,t) - \tilde{\boldsymbol{r}}_i(s_k,t_{\mathrm{ref}})] \cdot \boldsymbol{n}_i(s_k) \tag{5}$$

where $u_{\mathrm{n},i}(s_k,t)$ is the corrected normal displacement at sampling position $s_k$ along GB $i$ (Fig. 2c), $t_{\mathrm{ref}}$ is the reference observation of the GB, and $\boldsymbol{n}_i(s_k)$ is the local unit normal to the reference GB. Averaging local normal displacements along each GB segment and evaluating net displacements over extended time intervals reduced localization noise (Supplementary Section S1), yielding one migration velocity per GB per analysis interval. Cumulative migration and projected GB geometry are detailed in Supplementary Sections S2 and S3, respectively.

## 3. Results

### 3.1. Validation of ML-based GB tracking

Figure 3a shows the GB centerlines predicted by the U-Net overlaid on a representative bright-field TEM image of nc Al, with the original image and corresponding GB probability map provided in Figure S2. The predicted centerlines closely follow the visible GB network, allowing individual GBs to be tracked over time (Supplementary Video S1). Figure S3 shows GB centerlines from successive frames overlaid after affine registration for two Al specimens. The centerlines largely overlap under nearly unloaded conditions (Fig. S3a), whereas the broader overlays during a deformation transient following plastic loading (Fig. S3b) indicate areas swept by migrating GBs. Figure 3b shows an enlarged view of the tracked GB network surrounding a growing grain in Al-200 during a deformation transient. The tracked GBs are colored by cumulative migration distance, showing substantial migration along some boundaries surrounding the grain while others remain nearly stationary. GB segments that could not be reliably tracked over time are shown in gray in Figure 3b and were excluded from quantitative analysis.

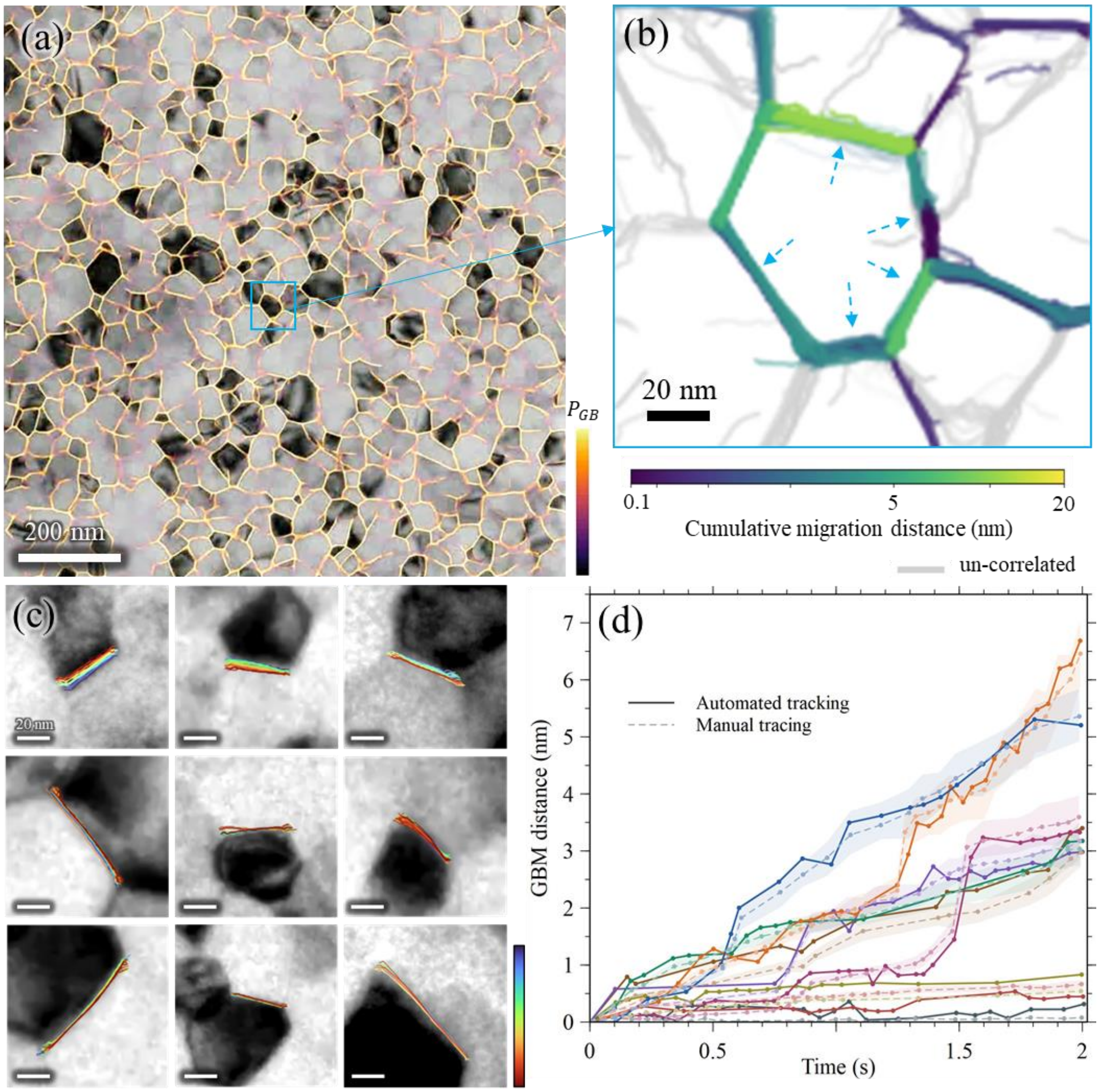

**Fig. 3.** Automated GB identification, tracking, and manual-tracing validation in nc Al. (a) Bright-field TEM image overlaid with U-Net-predicted GB centerlines. (b) Enlarged view of the region outlined in (a), with tracked GBs colored by cumulative migration distance and segments lacking reliable temporal associations shown in gray. Blue arrows indicate migration directions. (c) Cumulative GB overlays on the underlying TEM images for nine representative boundaries, colored by time step. (d) GB migration distance versus time, comparing automated tracking (solid lines) with independent manual tracing (dashed lines).

The tracking performance of the framework was evaluated using an in situ TEM video of the Al-200 specimen during a deformation transient. The framework successfully tracked 79% of visually traceable GBs, corresponding to approximately 22% of the total GB population within the field of view. To evaluate temporal tracking accuracy, GBs were manually traced throughout continuous video sequences. Of the 50 manually identified GB correspondences between consecutive frames (29 frames, in total of 1450 instances), 81% were recovered by the automated tracker, with no incorrect associations between distinct GBs. Tracking failures involved interrupted trajectories or the assignment of new track identities to the same GB, resulting in an average temporal coverage of 61%. To assess displacement accuracy, nine representative GBs, including six mobile and three nearly stationary boundaries, were independently traced at selected time points on the raw TEM images (Fig. 3c). Comparison of the automated and manual displacement histories yielded a mean absolute difference of 0.31 nm, equivalent to approximately 0.41 pixels at a spatial calibration of 0.75 nm $pixel^{-1}$ (Fig. 3d). Additional examples of automatically tracked GB trajectories for nine representative GBs in nc Ni are provided in Fig. S4.

### 3.2. GB migration during monotonic loading and deformation transients

To establish a baseline for interpreting GB migration during deformation transients, migration kinetics were first examined under monotonic tensile loading. The analyzed sequences are estimated to correspond to deformation approaching yielding (Fig. S5a, b), with initial apparent axial strains of approximately 0.44% and 0.39% and subsequent strain increments of 0.16% and 0.26% for Ni and Al-200, respectively. The population-averaged GB migration velocity and cumulative migration distance were determined following the procedures described in Supplementary Section S2. The cumulative GB migration distance increases nonlinearly with time in both specimens (Fig. 4a), with the population-averaged GB migration velocity increasing with both time and apparent axial strain (Figs. 4b, c).

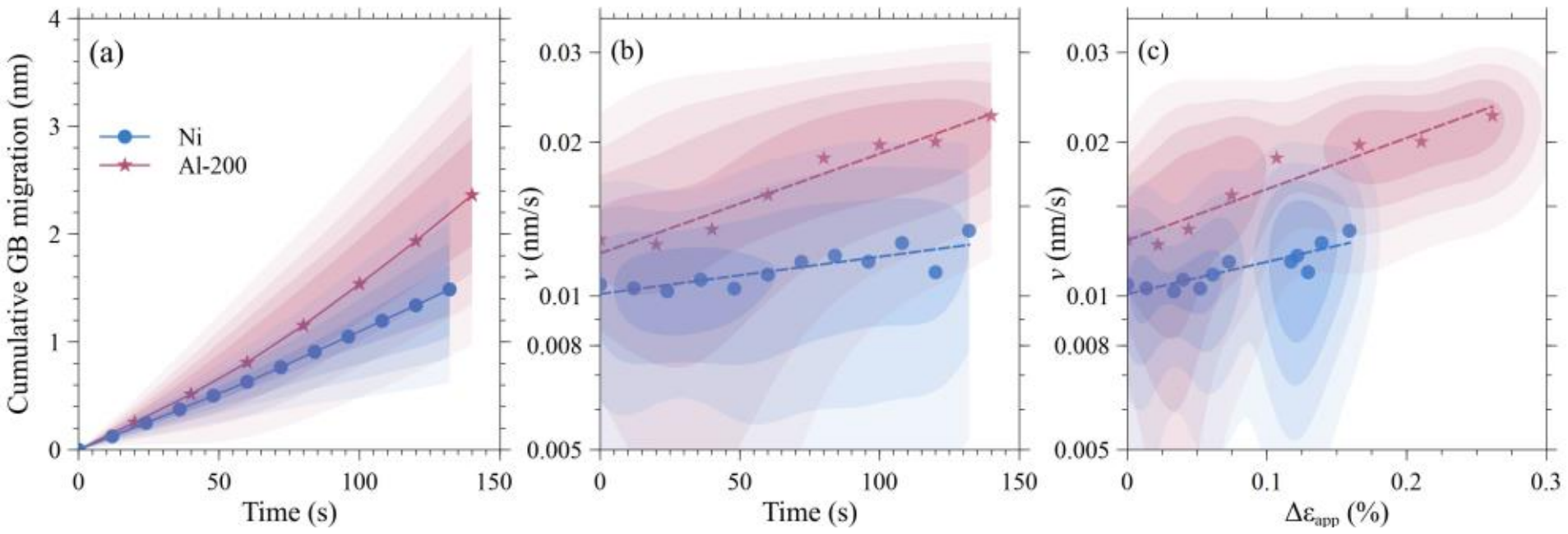

**Fig. 4.** GB migration during monotonic tensile loading of nc Ni and Al-200. (a) Cumulative GB migration distance and (b, c) Population-averaged GB migration velocity as a function of time and apparent axial strain increment, $\Delta\varepsilon_{\mathrm{app}}$, respectively. Dashed lines indicate empirical fits, and Shaded regions correspond to 20%, 40%, 60%, and 80% of the probability density, with darker shading indicating higher relative densities. To examine how GB migration kinetics vary with the evolving deformation state, three additional in situ TEM experiments were analyzed during deformation transients (Fig. 5, Supplementary Video S1-3). Because stress evolution could not be directly measured during high-magnification TEM imaging, the initial stresses and magnitudes of stress relaxation were estimated from representative mechanical responses of the same specimens reported in Refs. [18, 19] (Fig. S5c, d). The representative stress–strain curve agrees well with the available Ni measurements (Fig. S5c). At the onset of the transients, corresponding to approximately 4% plastic strain, the estimated stresses were 1.8 GPa for Ni, 400 MPa for Al-100, and 430 MPa for Al-200. The evolution of strain accumulation and stress relaxation during the transients is schematically illustrated in Fig. S5e–h. The Ni specimen underwent two transients separated by reloading at approximately $10^{-4}$ $s^{-1}$ to restore the stress level (an estimated increase of 310 MPa). Average GB migration velocity dropped continuously during each transient and rebounded after reloading (Figs. 5a, b), whereas Al-100 and Al-200 maintained relatively steady migration velocities across their transients despite ongoing deformation (Figs. 5d, e).

To quantify how migration velocity tracks concurrent deformation stage, we fit the data to an empirical exponential model $v = v_0 \exp(b\dot{\varepsilon}_{\mathrm{n}})$, where $v_0$ is the fitted velocity at zero normalized apparent strain rate, $b$ is a dimensionless fitting coefficient, and $\dot{\varepsilon}_{\mathrm{n}}$ is the normalized apparent strain rate obtained by dividing the apparent axial strain rate by $10^{-4}$ $s^{-1}$. The fitted coefficients b was 2.03 and 2.42 for the first and second Ni transients, respectively, compared with 0.14 for Al-100 and 0.30 for Al-200 (Figs. 5c, f). Across the respective measured strain-rate ranges, the fitted velocities varied by 112% and 164% in Ni, but only 3% and 11% in Al-100 and Al-200. These results indicate a stronger dependence of GB migration kinetics on the evolving deformation state in Ni than in Al.

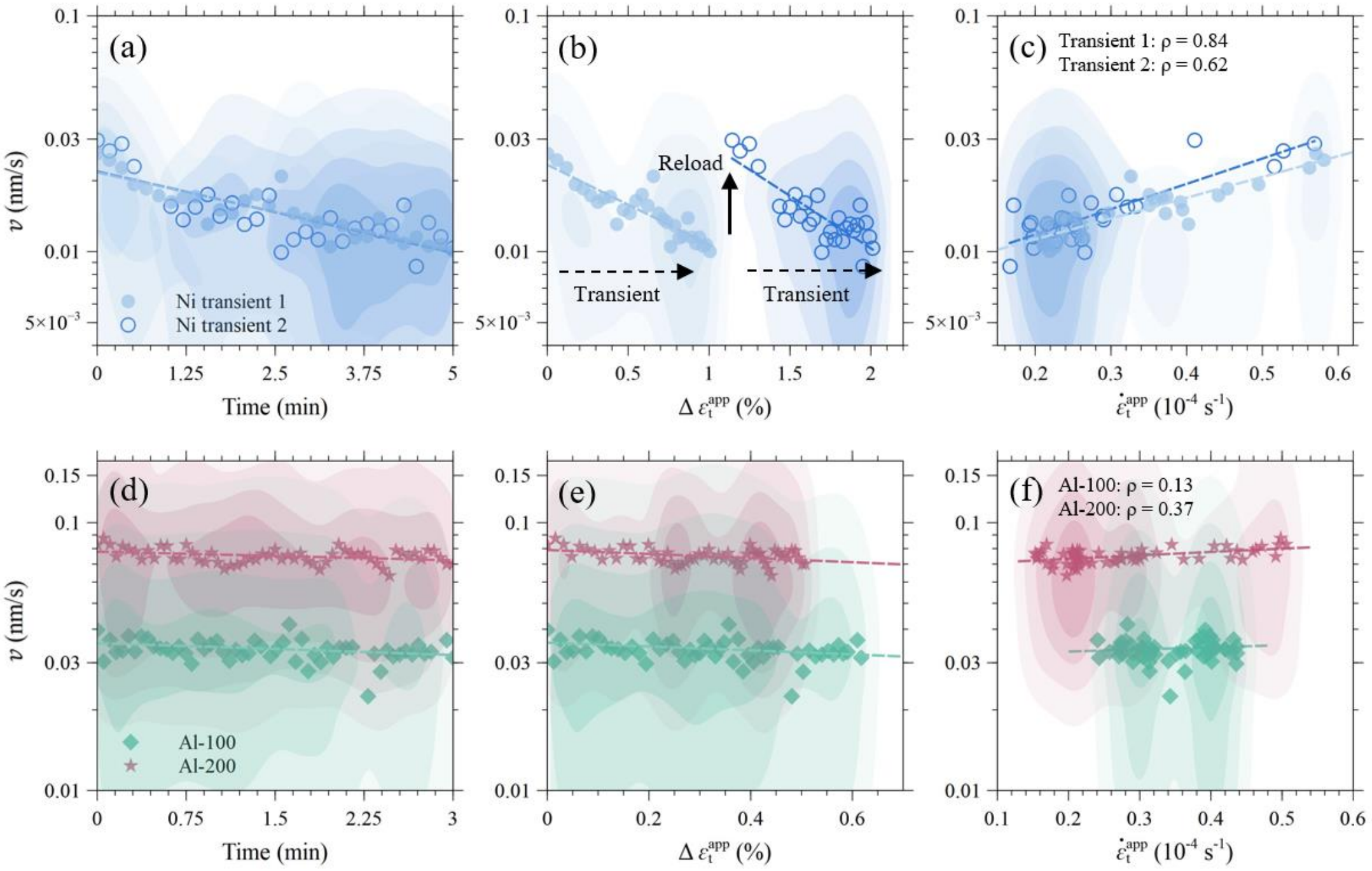

**Fig. 5.** Grain-boundary migration velocity during deformation transients in nanocrystalline Ni (top row) and Al (bottom row), plotted against (a, d) time, (b, e) apparent axial strain, and (c, f) apparent strain rate. Filled and open circles distinguish the first and second Ni transients, respectively. Dashed lines indicate empirical fits, with exponential fits in (c, f); $\rho$ denotes Spearman’s rank correlation coefficient. Shaded contours indicate the relative density.

### 3.3. Effect of boundary geometry

By maintaining the temporal identity of individual GB segments, the tracking framework enables direct correlations between migration velocities and local microstructural features across thousands of GB tracks. Figure 6 summarizes these relationships with respect to projected GB curvature and segment length using the same deformation transient datasets as in Fig. 5. The Ni, Al-100, and Al-200 datasets contain 593, 3,219, and 1,706 accepted GB tracks, respectively, with their spatial distributions shown in Fig. S5. The velocity distributions are broad and skewed toward higher velocities in all three specimens (Fig. 6a). Consistent with the population-averaged migration velocities shown in Figure 5, both the mean and median migration velocities of individual GBs are higher in Al-200 than in Al-100 (Fig. 6a). This difference persists when comparing migration velocities over a common apparent axial strain-rate range of $2.8–3.8 \times 10^{-5}$ $s^{-1}$, with average velocities of 0.033 and 0.076 nm $s^{-1}$ for Al-100 and Al-200, respectively (Figs. 5c, f). The projected GB curvature generally decreases with increasing segment length in all three specimens (Fig. 6b). The distributions shift toward longer segments and lower curvatures with increasing grain size. Within each specimen, migration velocity shows a weak positive correlation with projected curvature (Fig. 6c) and a weak negative correlation with segment length (Fig. 6d), with velocities spanning more than an order of magnitude at similar curvature or segment length.

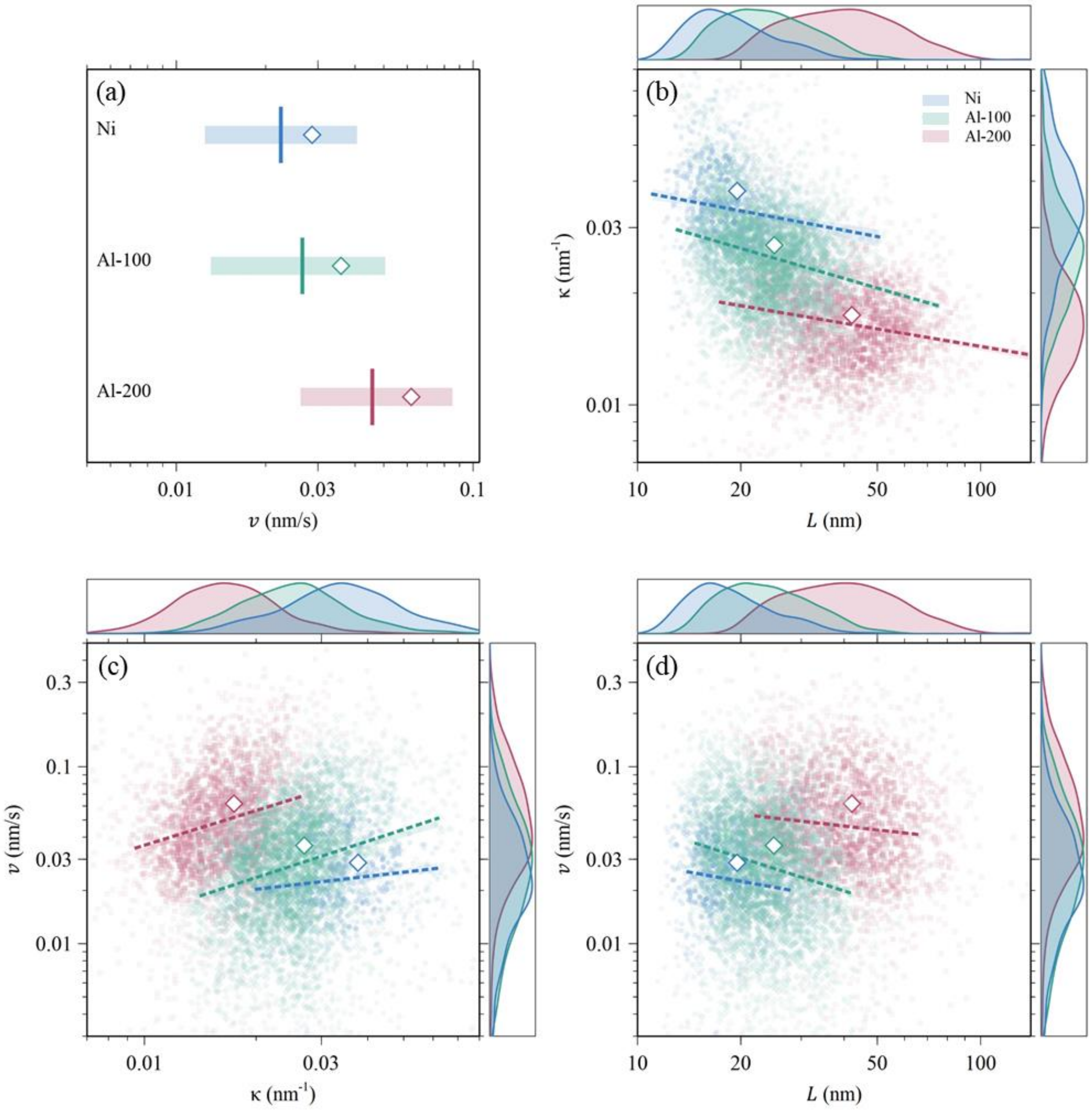

**Fig. 6.** Statistical analysis of GB migration velocities and projected GB geometry in nc Ni, Al-100, and Al-200 during deformation transients. (a) Summary of time-averaged GB migration velocities, with horizontal bands and vertical bars indicating interquartile ranges and medians, respectively. (b) Mean projected GB curvature ($κ$) versus segment length ($L$). (c) GB migration velocity ($v$) versus projected curvature. (d) GB migration velocity versus segment length. Diamonds in all panels indicate dataset means. In (b–d), individual points represent accepted GB track identities, dashed lines indicate empirical log–log fits, and marginal curves show the corresponding probability density distributions.

### 3.4. Effect of triple junctions

While tracking individual GBs provides information on their migration kinetics, tracking triple junctions (TJs) allows the geometrical evolution of the connected GB network to be examined. The displacement of a TJ can be accommodated by translation of its three adjoining GBs without changing their relative orientations, or it can be accompanied by changes in the opening angles between them. Figures 7a1–a9 illustrate different degrees of angular rearrangement associated with TJ migration during deformation transients in the three specimens. To quantify the extent to which the local GB configuration changes during TJ migration, the root-mean-square (RMS) change in the three opening angles was calculated as $S_\theta = [(\Delta\theta_1^2 + \Delta\theta_2^2 + \Delta\theta_3^2)/3]^{1/2}$, where $\Delta\theta_i$ is the change in the $i$th opening angle between the initial and final observations, as illustrated schematically in Fig. 7a10.

To assess how strongly TJ translation is coupled with angular rearrangement of the adjoining GBs, we examined the variation of $S_\theta$ with the magnitude of the net TJ displacement, $D$ (Figs. 7b1–b3). In Ni, larger TJ displacements tend to be accompanied by greater changes in the opening angles, yielding a positive correlation ($\rho = 0.55$). This coupling is weaker in Al-100 ($\rho = 0.28$) and Al-200 ($\rho = 0.29$). Moreover, the fitted slope of angular rearrangement per unit TJ displacement drops from 8.60° $nm^{-1}$ in Ni to 3.43 and 1.58° $nm^{-1}$ in Al-100 and Al-200, respectively, following the increase in mean grain size across the three specimens. The examples in Figs. 7a1–a9 illustrate this trend: a TJ displacement of 1.13 nm in Ni is accompanied by an angular rearrangement of 21.6° (Fig. 7a3), whereas a substantially larger displacement of 2.44 nm in Al-200 is accompanied by a smaller angular rearrangement of 12.5° (Fig. 7a9). Together, these results suggest that TJ translation involves greater angular rearrangement of the adjoining GBs per unit displacement in finer-grained microstructures.

To quantify the spatial extent of TJ–GB coupling, we compared the local normal displacement of each GB ($u_n$) with the displacement of its adjoining TJ projected along the same GB normal ($T$), as illustrated schematically in Fig. 7a11. Near the TJs, all three specimens exhibit positive correlations (Fig. 7c1), with Spearman correlation coefficients of 0.53 (Ni), 0.64 (Al-100), and 0.69 (Al-200). The corresponding fitted slopes, 0.55, 0.58, and 0.68, show that local GB displacement is, on average, smaller than expected for a uniform translation of the adjoining TJ. Farther from the junction, both the correlation coefficients and fitted slopes drop (Fig. 7c2). Figure 7c3 shows a progressive decrease in the correlation coefficient with increasing distance from the TJ across all three specimens.

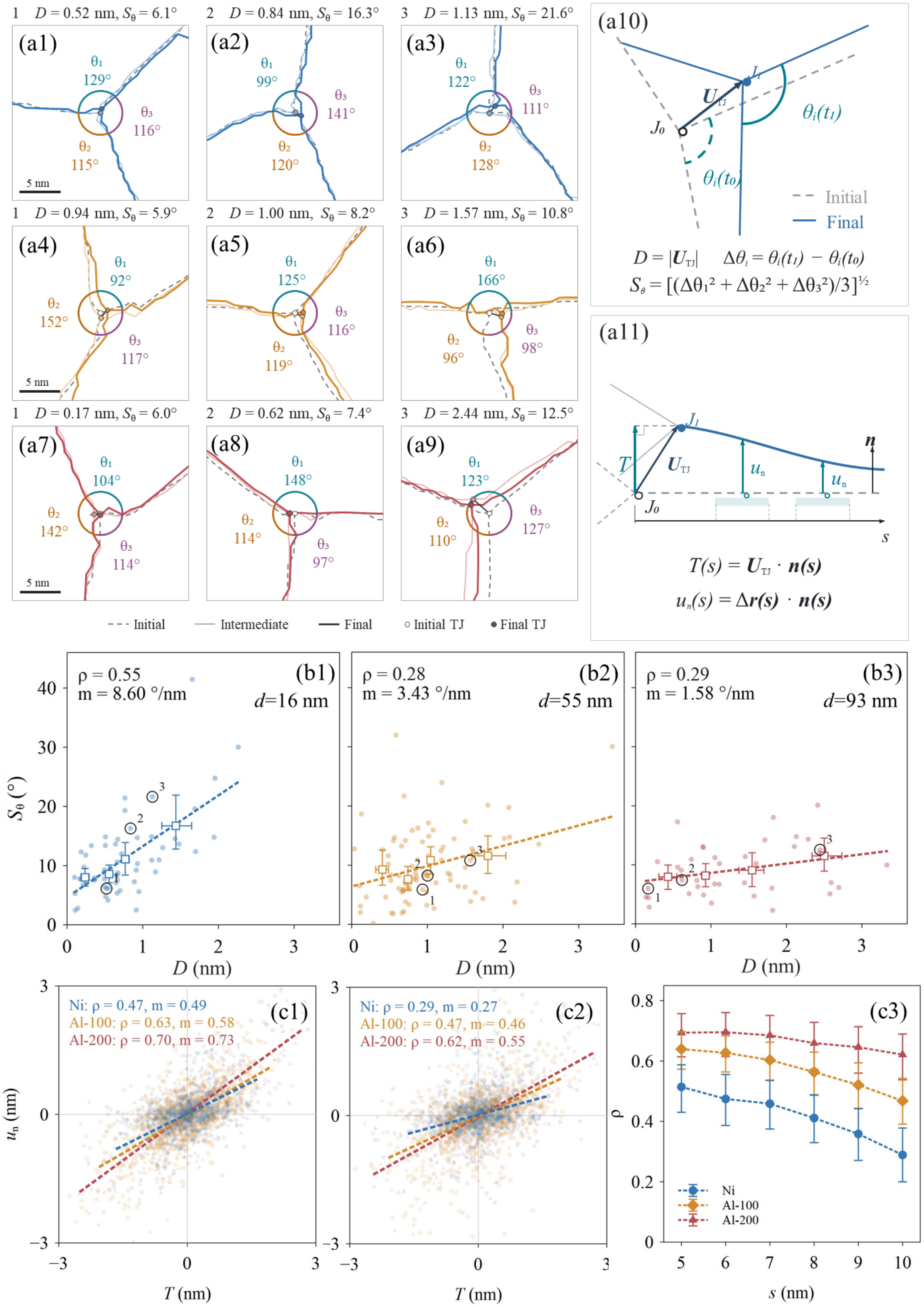

**Fig. 7.** Triple junction (TJ) migration and its coupling with adjoining GBs in nc Ni, Al-100, and Al-200. (a1–a9) Superimposed GB configurations at three successive observations for selected TJs in Ni (top row), Al-100 (middle row), and Al-200 (bottom row). Dashed, light-colored, and dark-colored lines

represent the initial, intermediate, and final GB positions, respectively. Colored arcs indicate the three initial opening angles, $\theta_1$, $\theta_2$, and $\theta_3$. Open and filled circles denote the initial and final TJ positions, respectively. (a10) Schematic defining the net TJ displacement, $D$, and changes in the opening angles, $\Delta\theta_i$, used to quantify angular rearrangement. (a11) Schematic illustrating the measurement of local normal GB displacement, $u_n$, and the projection of TJ displacement, $T$, along the local GB normal at different distances from the TJ. (b1–b3) RMS opening-angle change, $S_\theta$, as a function of net TJ displacement, $D$, for the three specimens. Open squares and error bars represent the means of four equal-population bins and their 95% bootstrap confidence intervals, respectively. Circled data points correspond to the examples in (a1–a9). (c1, c2) $u_n$ as a function of $T$, measured over arclength intervals of 6–10 and 12–16 reference pixels from the TJ, respectively. (c3) Evolution of the Spearman correlation coefficient, $\rho$, between $u_n$ and $T$ with increasing distance from the TJ. Error bars represent 95% bootstrap confidence intervals. Dotted lines in (b1–b3) and (c1, c2) represent linear fits, with the corresponding slopes, $m$, indicated.

## 4. Discussion

By coupling automated GB tracking with in situ TEM deformation, the present framework opens the door for statistical examination of GB migration kinetics in relation to mechanical loading and GB network geometry. We first compare the response of GB velocities in Ni and Al, followed by a comparison of the two Al films to examine the influence of geometrical constraints. During monotonic loading, GB migration accelerates in both Ni and Al (Fig. 4b), consistent with the progressive activation of GB motion with increasing applied stress. In nc Al, He et al. [28] identified a critical shear stress for initiating GB migration associated with local GB pinning, while other in situ TEM studies have similarly reported substantially faster GB migration in highly stressed regions of nc Al [19, 29].

While increasing stress promotes GB migration in both materials, their responses to a subsequent deformation transient differ considerably. During transients, GB velocities decrease substantially in Ni but remain nearly constant in Al. Given the weak, nearly random out-of-plane textures of both Ni and Al (Figs. 1d, e), texture effects are not considered further. To interpret this material dependence, we consider two factors: the thermal activation of GB motion and the role of dislocation activity in driving and accommodating GB migration.

First, differences in homologous temperature may influence the mechanical assistance required to sustain GB migration. Our previous study of nc Ni [17] showed that stress-assisted grain growth at room temperature (0.17 $T_m$, where $T_m$ is the absolute melting temperature) was primarily governed by differential yielding, whereas a modest increase in temperature (to 0.22 $T_m$) facilitated stress-assisted GB migration by reducing kinetic limitations. Thomas et al. [30] showed through molecular dynamics (MD) simulations that constraints on shear-coupled GB migration generate internal stresses that can eventually arrest boundary motion unless accommodated through plastic deformation or switching between disconnection modes. Increasing temperature can facilitate the activation of additional disconnection modes, which can accommodate GB migration with less net shear deformation and thereby reduce the buildup of back stresses. The higher homologous temperature of Al at room temperature (0.32 $T_m$) may therefore allow GB motion to persist as the applied stress decreases. Izadi et al. [10] similarly observed continued GB migration and grain rotation during unloading of ultrafine-grained Al films.

Second, differences in dislocation–GB interactions may contribute to the material dependence of GB migration kinetics. Su and Kacher [31] showed that differences in stacking fault energy and slip planarity lead to localized stress concentrations near GBs in Ni, whereas extensive cross-slip in Al promotes a more homogeneous distribution of plastic strain. Dislocation–GB interactions can also directly facilitate GB migration, as Jiang et al. [32] associated boundary motion in nc Ni with the formation of disconnections during slip transmission. A reduction in dislocation activity during deformation transients could therefore reduce both the local mechanical driving forces and the generation of disconnections, contributing to the reduction in GB migration velocity in Ni. In contrast, Legros et al. [33] observed stress-driven GB migration in nc Al preceding detectable intragranular dislocation activity, demonstrating that boundary motion does not necessarily require prior intragranular slip in Al. The persistence of GB migration in Al during deformation transients may thus reflect a weaker dependence on concurrent dislocation activity.

While the comparison between Ni and Al highlights the material dependence of GB migration kinetics, comparison between the two Al films provides insight into the influence of grain size within the same material. Both GB migration velocity and migration distance increase from Al-100 ($d$ = 55 nm) to Al-200 ($d$ = 93 nm), suggesting that individual GBs become increasingly mobile with increasing grain size. This observation is somewhat counterintuitive given that GB-mediated deformation is generally expected to become less active with increasing grain size. Our results suggest, however, that a reduced contribution of GB-mediated mechanisms to overall plastic deformation does not necessarily imply reduced migration activity at individual GBs. Within individual specimens, GB migration velocity shows a weak positive correlation with projected curvature and a weak negative correlation with segment length (Figs. 6c, d). Similarly, no correlation between GB velocity and curvature was observed during thermal grain growth in much coarser-grained Ni using high-energy X-ray diffraction microscopy [34] and in atomistic simulations of nc Al [35]. Qiu et al. [36] attributed such deviations from curvature-driven migration primarily to internal stresses generated during shear-coupled GB migration. The TJ analysis (Fig. 7) provides insight into two aspects of GB network geometry that may contribute to this grain-size dependence. First, the coupling between TJ translation and angular rearrangement weakens with increasing grain size, implying that TJ migration in finer-grained microstructures requires greater geometrical adjustment of the adjoining GBs per unit displacement. Second, the strong correlation between TJ and local GB motion decays with distance from the junction. Consequently, in smaller-grained microstructures, a larger fraction of the GB network may be affected by constraints associated with TJ drag. This interpretation aligns with atomistic simulations of thermal grain growth in nc Ni by Farkas et al. [37], who attributed reduced GB mobility at finer grain sizes to the growing influence of low-mobility regions near TJs.

More broadly, these observations challenge the conventional assumption that GB-mediated plasticity becomes negligible as grain size increases. Recent atomistic simulations by Pan et al. [38] clarify this distinction: although the overall fractional contribution of GB plasticity to macroscopic deformation decreases with grain coarsening, the local intensity of plastic deformation at individual GBs actually increases. Our experimental results align with this interpretation. A larger grain size reduces overall GB density but does not necessarily suppress individual GB activity; rather, reduced geometrical constraints of the surrounding GB network may facilitate larger and faster displacements at individual boundaries.

The different temporal responses of GB migration, together with the various correlations with local GB geometry, highlight the difficulty of predicting GB motion during plastic deformation. Although previous studies have demonstrated the importance of grain size [39], crystallographic orientations [17], the stability of the GB network [6, 18, 28, 39], and loading conditions [17, 40], their relative contributions to the migration kinetics of individual GBs remain difficult to establish. Coupling the present tracking framework with crystallographic orientation mapping and local strain measurements under controlled environmental and loading conditions could help distinguish the roles of GB character, local driving forces, and GB mobility in governing migration kinetics. Such measurements would provide an experimental basis for developing and validating physically based models of GB migration under thermal and mechanical loading.

## 5. Conclusions

The present study combines ML-assisted GB tracking with in situ TEM deformation experiments to examine the migration kinetics of individual GBs and their collective behavior in nc Ni and Al films. The main conclusions are as follows:

1. The ML-assisted GB tracking framework enables quantitative, time-resolved measurements of migration kinetics across thousands of GB tracks, capturing the spatial heterogeneity, temporal evolution, and collective behavior of GB migration that are obscured by conventional grain-size measurements.

2. The evolution of GB migration kinetics during deformation transients is material dependent. GB migration velocities in Ni exhibit a strong dependence on deformation rate, whereas those in Al are relatively insensitive to changes in deformation stages, likely reflecting differences in the thermal activation of GB motion and its coupling to concurrent dislocation activity.

3. Both GB migration velocity and migration distance increase with grain size across nc Al. This trend is attributed in part to reduced geometrical constraints imposed by TJs, as evidenced by a weaker coupling between TJ translation and angular rearrangement at larger grain sizes, alongside a spatial decay in TJ-GB coupling away from the junction.

# Acknowledgments

The authors gratefully acknowledge support by the U.S. Department of Energy (DOE), Office of Science, Basic Energy Sciences (BES) Materials Science and Engineering (MSE) Division under Award #DE-SC0018960.

# Supplementary information

Yichen Yang [a*], Yazhuo Liu [a], Ting Zhu [a], Olivier Pierron [a], Josh Kacher [b]

[a] Woodruff School of Mechanical Engineering, Georgia Institute of Technology, Atlanta, GA 30332, USA

[b] School of Materials Science and Engineering, Georgia Institute of Technology, Atlanta, GA 30332, USA

* Corresponding author: yyang3025@gatech.edu

As shown in Figure S1, the axial strain in nc Ni increased by approximately 1.2% over 5 min, while the strain rate decreased from approximately $6.8 \times 10^{-5}$ to $1.8 \times 10^{-5}$ $s^{-1}$, allowing GB migration kinetics to be examined over a range of strain rates within a single transient.

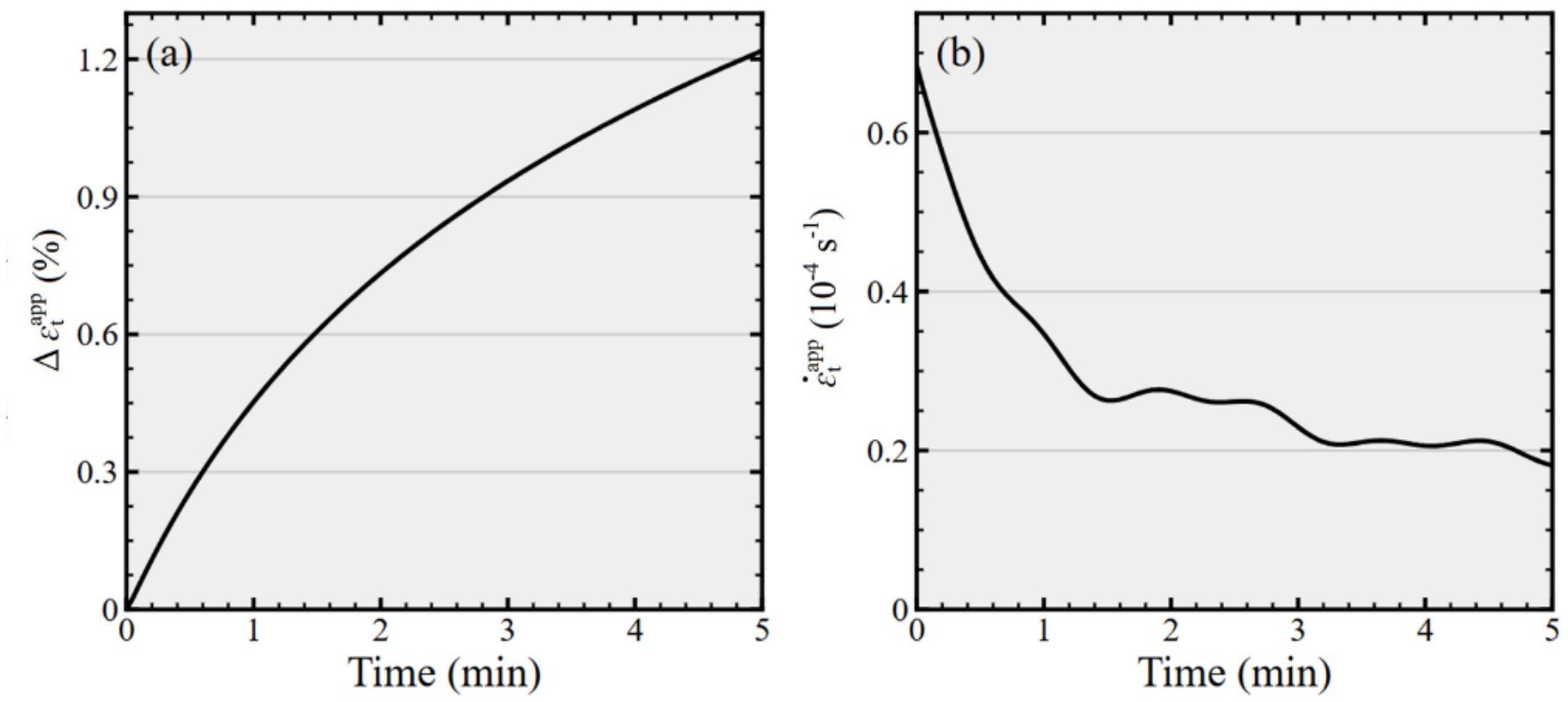

**Fig. S1.** Image-derived (a) increase in apparent axial strain relative to the onset of a Ni deformation transient and (b) corresponding apparent axial strain rate.

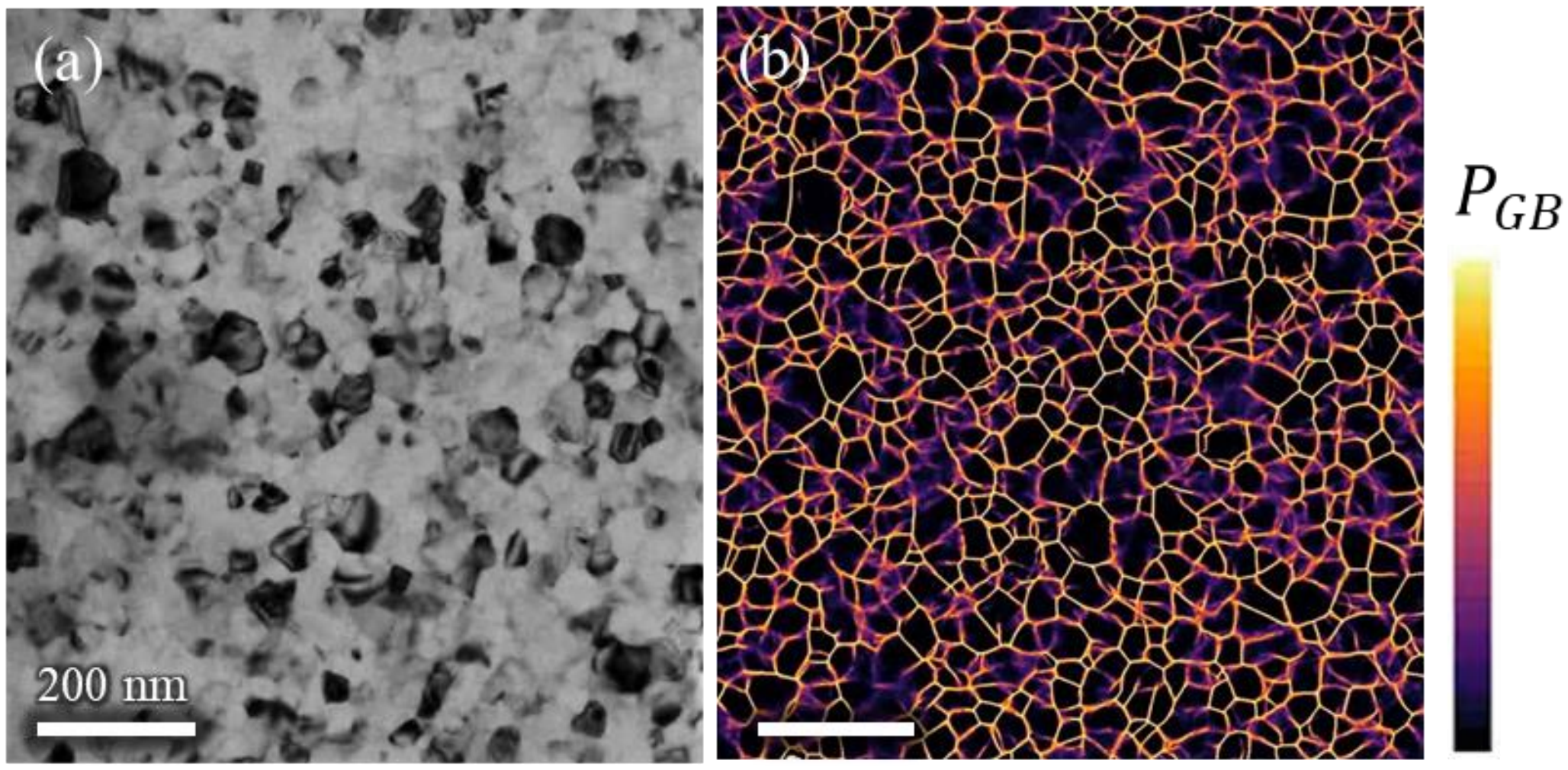

**Fig. S2.** (a) Representative bright-field TEM image of nc Al and (b) corresponding GB probability map generated by the trained U-Net.

Temporal GB tracking is demonstrated using two in situ TEM videos, one exhibiting negligible grain growth and the other pronounced grain growth. After affine registration, GB centerlines from successive frames overlap closely in the former (Fig. S3a), whereas migration trajectories are visible in the latter (Fig. S3b). Regions with ambiguous temporal correspondence were excluded from quantitative migration analysis.

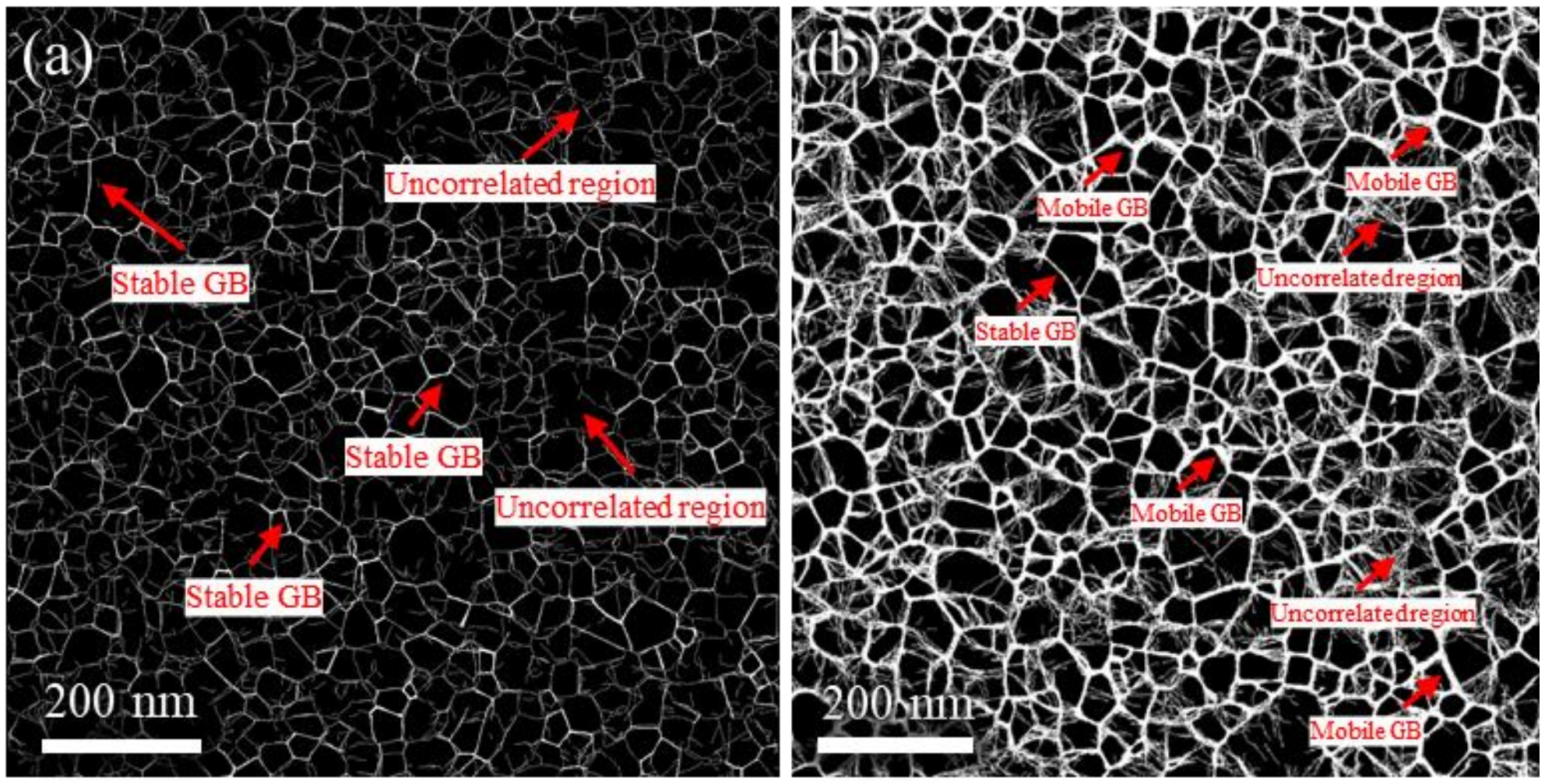

**Fig. S3.** Automated GB tracking in nc Al. Cumulative overlays of GB networks from successive frames after affine registration for specimens exhibiting (a) negligible GB migration under nearly unloaded conditions and (b) GB migration during a deformation transient following plastic loading. Red arrows identify stable GBs, mobile GBs, and regions with ambiguous temporal correspondence (uncorrelated regions).

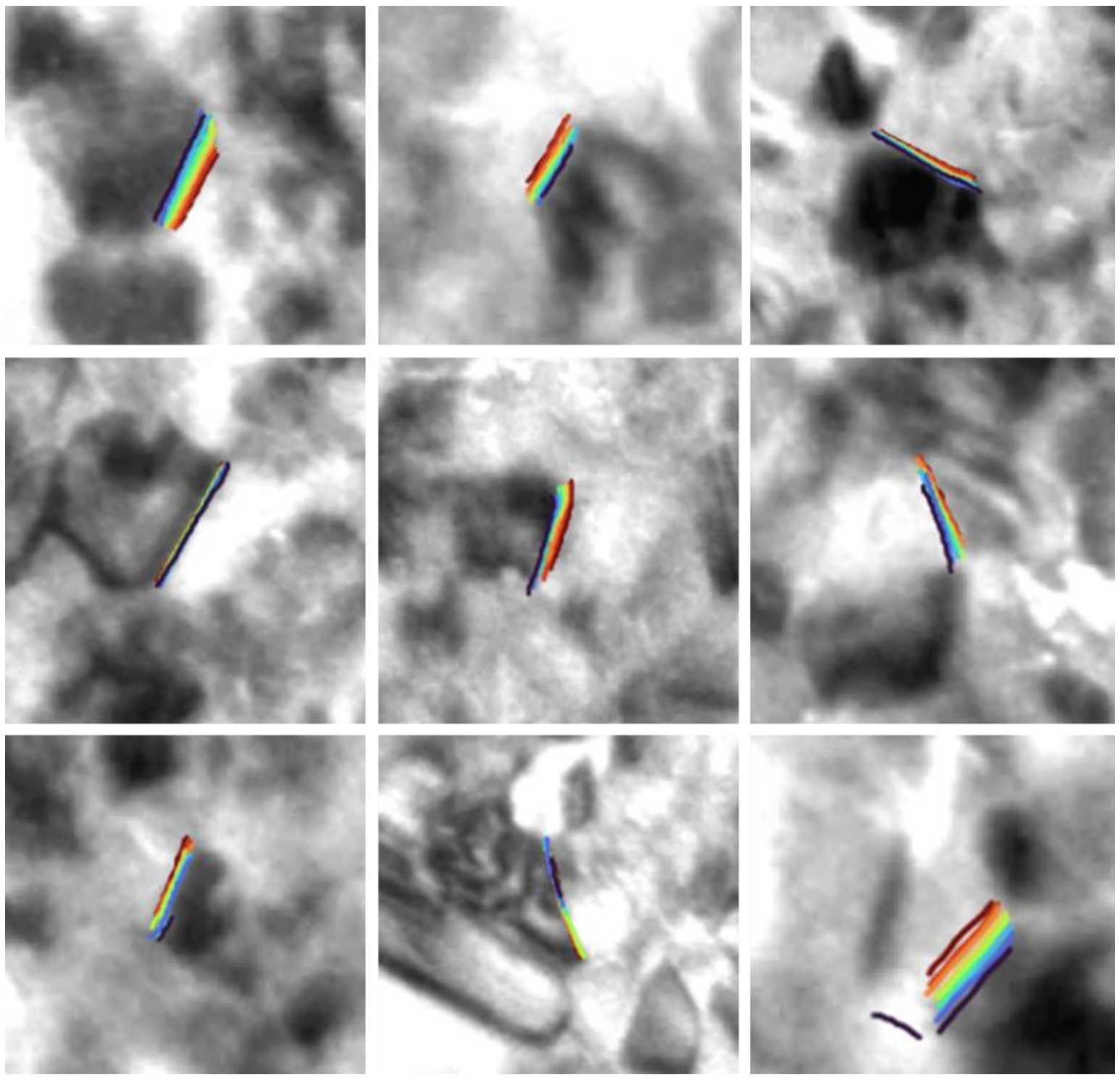

**Fig. S4.** Temporal overlays of nine representative GBs in nc Ni obtained by automated tracking. Colors indicate successive GB positions over time, progressing from blue to red.

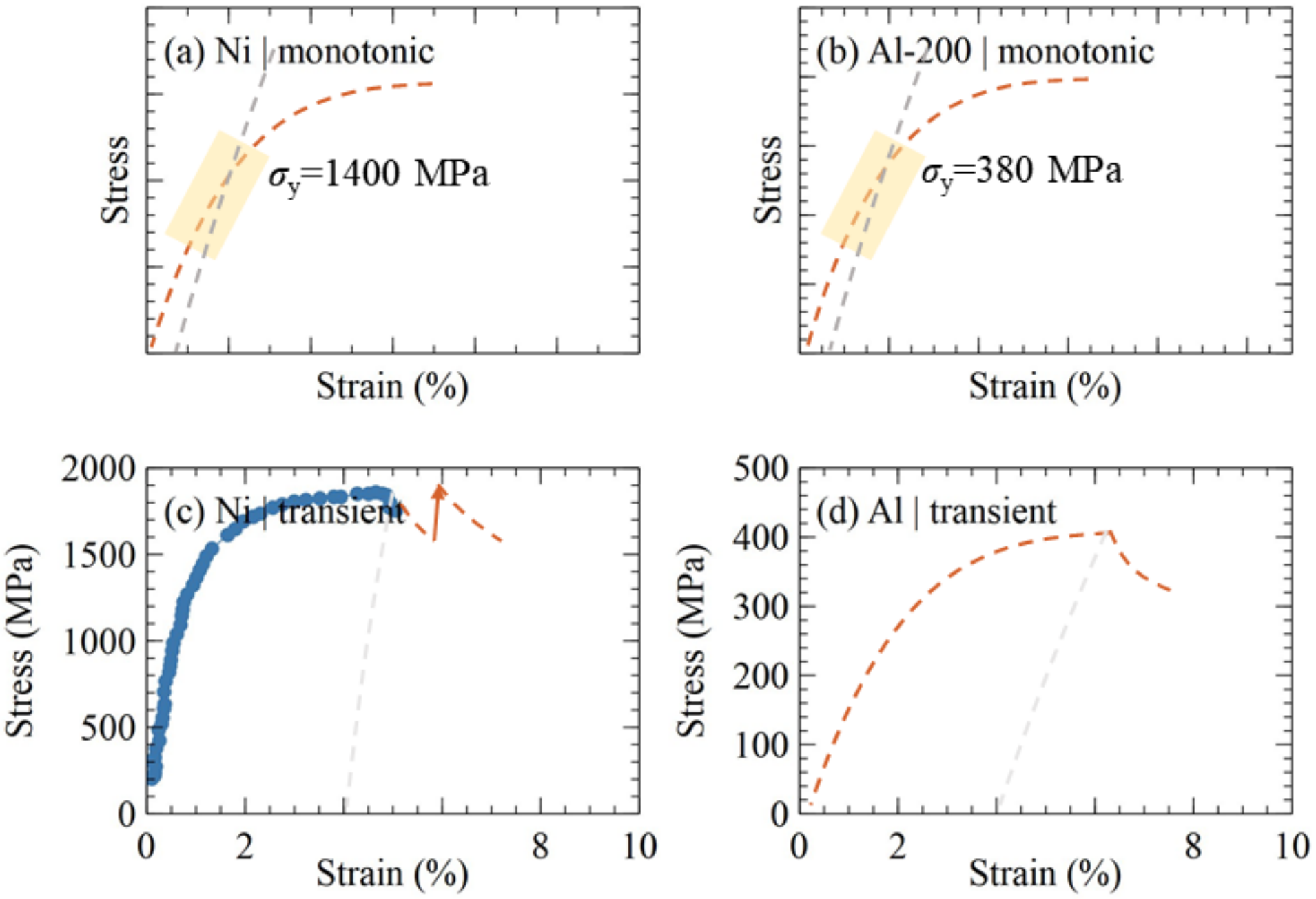

Fig. S5. Stress–strain responses and schematic loading conditions for monotonic tensile loading and deformation transients in nc Ni and Al. (a, b) Schematic stress–strain responses during monotonic loading, with shaded regions indicating the approximate loading regime analyzed. (c, d) Estimated stress–strain responses for the transient experiments based on representative stress-strain curves and relaxation magnitudes reported in Refs. [18, 19]. Blue symbols in (c) denote experimentally measured values available in this study.

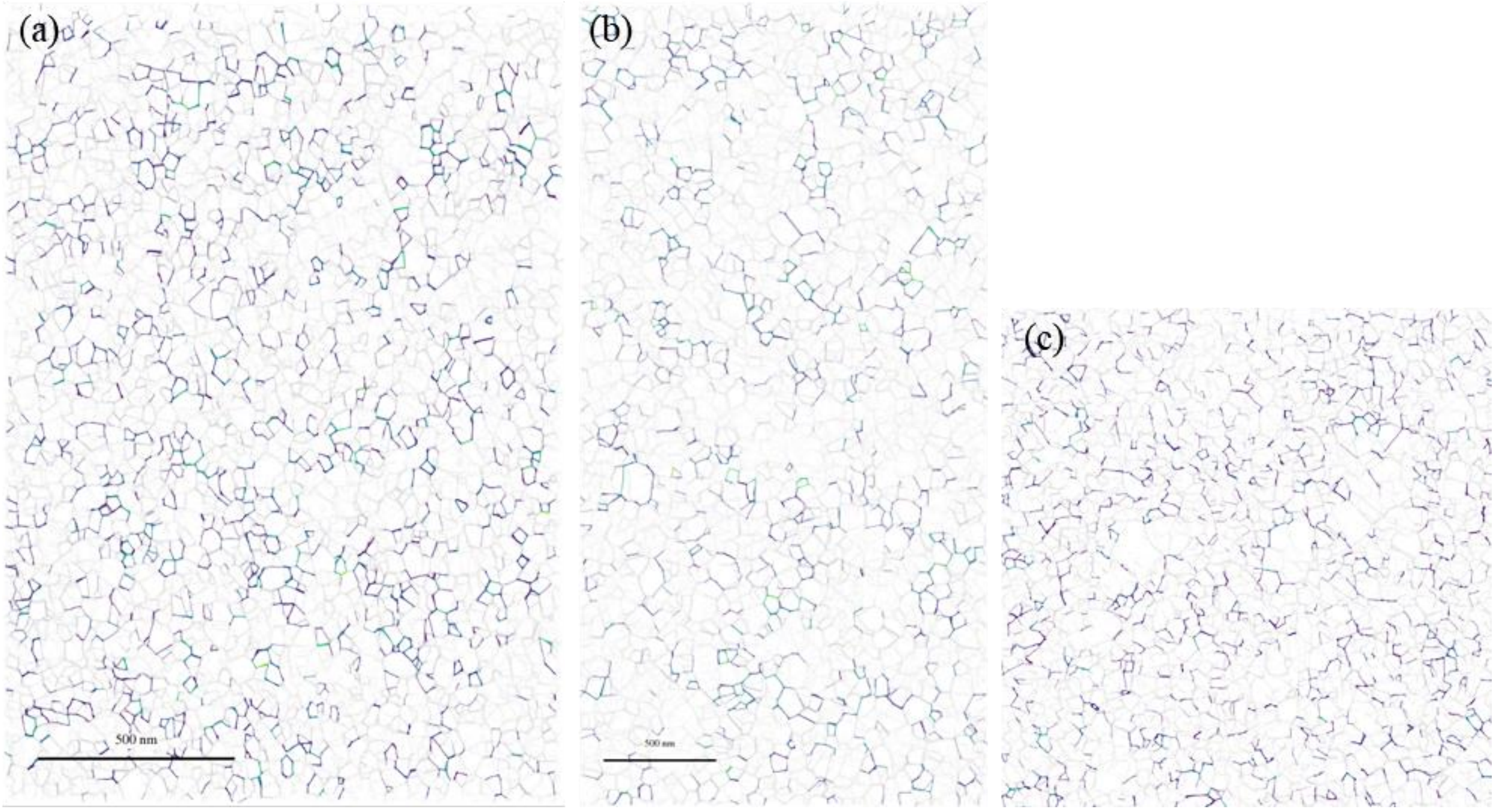

**Fig. S5.** Spatial distributions of accepted GB tracks in (a) Al-100, (b) Al-200, and (c) Ni. Colored and gray lines indicate tracked and untracked GB segments, respectively.

## S1. Population-level GB migration metrics

Candidate GB associations were evaluated using spatial proximity, path overlap, normal-displacement consistency, and junction connectivity. A minimum path overlap was generally required, with a lower threshold permitted when matching junction identities independently supported the association. Ambiguous matches were rejected.

Two approaches were adopted to reduce the influence of GB-localization uncertainty. First, GB migration was evaluated over sliding time window of longer tracking intervals by accumulating normal displacements before taking their magnitude to minimize artificial contributions from frame-to-frame fluctuations. Second, population-level statistics reduce the influence of isolated uncertainties. Because migration rates are calculated from locally matched GB segments, continuous tracking throughout the entire experiment is not required. Track fragmentation may overestimate the number of unique GB identities but does not directly affect migration rates calculated from correctly matched segments.

The characteristic GB migration rate of the accepted population was represented by the average,

$$V_{\mathrm{GBM}}(t) = \mathrm{mean}_{\mathrm{i} \in \mathrm{A}(t)}\left[v_i^{\mathrm{GBM}}(t)\right].$$

Here, $A(t)$ denotes the set of GB tracks satisfying the tracking and acceptance criteria over the time interval associated with $t$, and $v_i^{\mathrm{GBM}}(t)$ is the migration velocity of the $i$th GB, calculated by dividing the magnitude of its net normal displacement by the duration of the corresponding time interval. Track identities represent accepted temporal associations and do not necessarily correspond to distinct physical boundaries. Track fragmentation can therefore increase the number of recorded identities without increasing the number of independent GBs.

## S2. Accumulated GB motion

The cumulative GB migration distances presented in Figures 4b and 4c were obtained by numerically integrating the population-averaged GB migration rate over time:

$$D_{\mathrm{GBM}}(t) = \int_0^t V_{\mathrm{GBM}}(\tau) \, d\tau$$

Here, $V_{\mathrm{GBM}}(\tau)$ is the population-averaged GB migration rate defined in Section S1. The integration was evaluated by summation over successive analysis time intervals. Because the accepted GB population may vary over time, $D_{\mathrm{GBM}}(t)$ represents a population-level measure of accumulated GB motion rather than the cumulative migration distance of a fixed population of GBs.

The measured GB displacements are corrected for affine specimen deformation but may retain contributions from heterogeneous local deformation and changes in diffraction contrast. Together with finite temporal resolution and incomplete tracking, these effects limit the interpretation of individual boundary trajectories. Nevertheless, the population-scale measurements provide access to temporal and boundary-to-boundary variations in migration that cannot be obtained from changes in average grain size alone.

## S3. Projected GB geometry

Observed GB length and projected curvature were used as secondary geometric descriptors. For a centerline represented by ordered sampling points $\boldsymbol{r}_{\mathrm{i,k}}$, the observed segment length was calculated as

$$L_i = \mathrm{p} \sum_{\mathrm{k}=1}^{N_i-1} \| \boldsymbol{r}_{\mathrm{i,k+1}} - \boldsymbol{r}_{\mathrm{i,k}} \|,$$

where $p$ is the spatial calibration and $N_i$ is the number of centerline sampling points.

The local projected curvature of the two-dimensional centerline was calculated as

$$\kappa(s) = \frac{|x'^{(s)} y''^{(s)} - y'^{(s)} x''^{(s)}|}{[x'^{(s)^2} + y'^{(s)^2}]^{3/2}}$$

The spatial derivatives of the GB centerlines were obtained using third-order Savitzky–Golay polynomial fitting with a target window length of approximately one-fifth of the GB segment length to reduce the influence of local fluctuations arising from GB segmentation and pixel discretization. The mean projected curvature of each GB segment was calculated by averaging the local curvature along its centerline. These values were subsequently averaged over all accepted observations of each GB track for the analysis in Figure 6.